# Crystallographic texture and magnetic anisotropy of $CeCo_5$ nanomagnets with functional gradient prepared via a simple melt-spinning route[*]

ZHA Liang[1, †], WANG Fanggui[2], LIN Zhongchong[3], YANG Wenyun[5], DU Honglin[5], WANG Changsheng[5], CHE Renchao[1, 4, †], YANG Jinbo[5, †]

1. College of Physics, Donghua University, Shanghai 201620, China
2. State Key Laboratory of Rare Earth Permanent Magnet Materials, Hefei 230041, China
3. College of Physics and Energy, Fujian Normal University, Fuzhou 350117, China
4. Laboratory of Advanced Materials, Fudan University, Shanghai 200438, China
5. State Key Laboratory for Mesoscopic Physics, School of Physics, Peking University, Beijing 100871, China

**Abstract** $CeCo_5$ is an attractive light-rare-earth 1∶5 permanent-magnet compound because Ce is abundant and cost-effective, yet its practical development has been hindered by the difficulty of simultaneously controlling phase purity, crystallographic texture, microstructure, and magnetic anisotropy. In this work, single-phase $CeCo_5$ nanomagnets with a self-organized functional gradient are prepared via a simple high-speed melt-spinning route. Precursor ingots are fabricated by arc melting high-purity Ce and Co, followed by melt spinning at wheel speeds of 40 and 50 m/s. Surface-resolved X-ray diffraction reveals that the wheel-side surface develops a pronounced $c$-axis texture, with the magnetic easy axis preferentially aligned parallel to the ribbon plane, whereas the free side retains a nearly random grain orientation. This asymmetric crystallographic texture gives rise to clear macroscopic magnetic anisotropy. For the ribbon prepared at 40 m/s, the in-plane remanence ratio reaches $M_r/M_s = 0.60$, markedly higher than the out-of-plane value of 0.38; the corresponding values for the 50 m/s ribbon are 0.58 and 0.33, respectively. Neutron diffraction refinement at 293 K confirms the $CaCu_5$-type hexagonal structure (space group $P6/mmm$, lattice parameters $a$ =

4.952(1) Å and $c$ = 3.979(1) Å) and a ferromagnetic structure with propagation vector $k$ = (0, 0, 0). TEM-based grain-size statistics show that increasing the wheel speed refines the grains from approximately 400 nm at 40 m/s to approximately 300 nm at 50 m/s. Lorentz transmission electron microscopy further reveals the evolution of magnetic domains from weakly contrasted quasi-single-domain features to clear ripple-like and labyrinthine multidomain structures, indicating enhanced exchange coupling and domain-wall pinning in the finer-grained ribbons. The intrinsic functional gradient is attributed to directional solidification induced by rapid heat extraction at the wheel interface and slower cooling near the free surface. These results demonstrate that melt spinning can integrate phase formation, texture engineering, and functional-gradient design in $CeCo_5$, providing a scalable route toward low-cost, rare-earth-lean permanent magnets with reduced dependence on critical rare-earth elements.

doi: 10.7498/aps.75.20260439
cstr: 32037.14.aps.75.20260439

Funds: Project supported by the Advanced Materials-National Science and Technology Major Project, China (Grant No. 2025ZD0618000).

† **Corresponding author:** E-mail: zhaliang@dhu.edu.cn; rcche@fudan.edu.cn;jbyang@pku.edu.cn

# 1 Introduction

The rare-earth cobalt intermetallic compound series $RECo_5$ holds a significant position in the field of permanent magnet materials due to its excellent uniaxial magnetocrystalline anisotropy and high Curie temperature[1-10]. Among these, samarium cobalt alloys ($SmCo_5$) and praseodymium cobalt alloys ($PrCo_5$) are the most typical representatives. Their magnetocrystalline anisotropy constants $K_u$ can reach 11-20 $MJ/m^3$ and 8.1 $MJ/m^3$, respectively, while their Curie temperatures $T_c$ are 727 ℃ and 620 ℃, respectively[5,6]. As a typical representative of light rare-earth cobalt compounds, cerium cobalt alloys ($CeCo_5$) have historically exhibited relatively poor coercivity. This is attributed to the intermediate valence state of cerium and the difficulty in precisely controlling the microstructure[5,6]. However, $CeCo_5$ has recently regained attention as a research hotspot in permanent magnet materials. This resurgence is driven by the abundant resources and low cost of cerium. Furthermore, despite lattice parameter anomalies and a slight decrease in Curie temperature caused by the partial delocalization of 4f electrons, $CeCo_5$ maintains intrinsic uniaxial magnetic anisotropy comparable to that of yttrium cobalt alloys ($YCo_5$)[10,11].

With continuous breakthroughs in rapid solidification technology and microstructure control methods, the performance optimization of light rare-earth cobalt-based permanent magnet materials has encountered new opportunities[1,5,9-13]. Previous studies have shown that $RECo_5$ series alloy ribbons doped with rare-earth elements such as Y, Pr, and Sm, prepared via melt spinning, exhibit a preferred orientation with the *c*-axis parallel to the ribbon plane[9,10,14-16]. In contrast, $CeCo_5$ thin films prepared by epitaxial growth on aluminum oxide ($Al_2O_3$) substrates demonstrate perpendicular anisotropy[5]. However, current research on $CeCo_5$ materials remains insufficient. Existing preparation processes struggle to simultaneously achieve synergistic control of single-phase structure, significant crystal texture, and functional gradients. The formation mechanism of texture gradients and their regulatory effects on macroscopic magnetic anisotropy remain unclear. These limitations restrict the application of $CeCo_5$ in low rare-earth-dependent permanent magnet materials.

Therefore, this study focuses on $CeCo_5$ nanomagnets. We employ high-speed melt spinning to directly synthesize single-phase $CeCo_5$ nanomagnets and systematically investigate the correlations among crystal texture, microstructure, and magnetic properties. Using characterization techniques such as X-ray diffraction, Lorentz transmission electron microscopy, and neutron diffraction refinement, we reveal the asymmetric texture characteristics. These include a strong *c*-axis preferred orientation on the wheel side and a nearly isotropic orientation on the free surface. We elucidate the regulatory role of directional solidification induced by asymmetric cooling in forming texture gradients. Additionally, we verify the enhancing effect of functional gradient structures on macroscopic magnetic anisotropy. This study provides a simple and feasible technical pathway for preparing low rare-earth content, high-performance functional gradient permanent magnet materials. It holds significant importance for promoting the engineering application of light rare-earth permanent magnet materials.

# 2 Experimental Methods

Polycrystalline $CeCo_5$ ingots were prepared using arc melting. Metallic cerium (Ce) with 99.9% purity and metallic cobalt (Co) with 99.9% purity served as raw materials. Arc melting was conducted under an argon (Ar) protective atmosphere. To compensate for cerium evaporation losses during melting, an additional 5% (by mass) of Ce was added to the raw materials. To ensure compositional uniformity, the ingots were remelted four times.

Nanocrystalline ribbons were prepared via melt spinning. The homogenized ingots were placed in an argon-protected atmosphere. A copper-wheel melt spinning device was used to prepare $CeCo_5$ nanocrystalline ribbons at wheel surface linear velocities of 40 m/s and 50 m/s. When the wheel speed increased to 60 m/s or higher, the brittleness of the ribbons increased significantly, failing to meet subsequent testing requirements. Therefore, these higher parameters were not adopted.

The following methods were used for material characterization and testing. 1) Room-temperature X-ray diffraction (XRD) analysis: CuKα radiation (wavelength $\lambda$ = 1.54187 Å) was used to test both the wheel side and the free surface of the ribbons to characterize crystal structure and texture features. 2) Magnetic property testing: A physical property measurement system (PPMS-9) was used to measure hysteresis loops at room temperature. Magnetic fields were applied along both the in-plane and out-of-plane directions of the ribbons. 3) Crystal and magnetic structure refinement: Refinement analysis of crystal and magnetic structures was performed based on neutron powder diffraction data collected at 293 K. 4) Magnetic domain structure observation: Ribbon samples were thinned by ion milling. Lorentz transmission electron microscopy (LTEM) was then used to observe magnetic domain morphologies in underfocus, in-focus, and overfocus modes.

# 3 Experimental Results

Figure 1(a) shows the X-ray diffraction patterns of the wheel side and free surface of $CeCo_5$ ribbons prepared at a wheel linear velocity of 40 m/s. The diffraction peaks on the free surface resemble those of randomly oriented polycrystalline powder. The relative intensities of the main diffraction peaks for the $CaCu_5$-type structure align with characteristics of isotropic grain orientation. In contrast, the intensity of the $(00l)$ plane diffraction peaks on the wheel side is significantly suppressed. Meanwhile, the diffraction peaks for $(hk0)$ planes, such as (110) and (200), are markedly enhanced. This indicates that a $c$-axis preferred orientation parallel to the ribbon plane forms only on the wheel side, meaning the magnetic easy axis is distributed in-plane. Similar local texture characteristics on the wheel-contact side are observed at a wheel speed of 50 m/s. This suggests that higher wheel speeds do not completely eliminate the directional solidification induced by asymmetric cooling near the wheel surface. However, this preferred orientation is primarily localized to the wheel-contact side, while the free surface remains nearly isotropic. Consequently, the sample exhibits a texture gradient distributed along the thickness direction, rather than a uniform strong texture throughout the entire ribbon. This aligns with patterns reported in the literature for rapidly quenched $SmCo_5$, $YCo_5$, and $PrCo_5$ ribbons, where high quenching rates favor directional solidification growth along low-energy crystal planes[14,15,17,18]. The formation of this texture stems from the intense cooling rate of approximately $10^6$ K/s at the wheel interface. This gradient allows grains with basal planes parallel to the heat flow direction to dominate during nucleation and growth. The difference in texture formation and disappearance rates compared to $SmCo_5$ may be attributed to the different melting points of the alloys. $CeCo_5$ has a lower melting point than $SmCo_5$, allowing the wheel-contact texture to persist even at higher speeds.

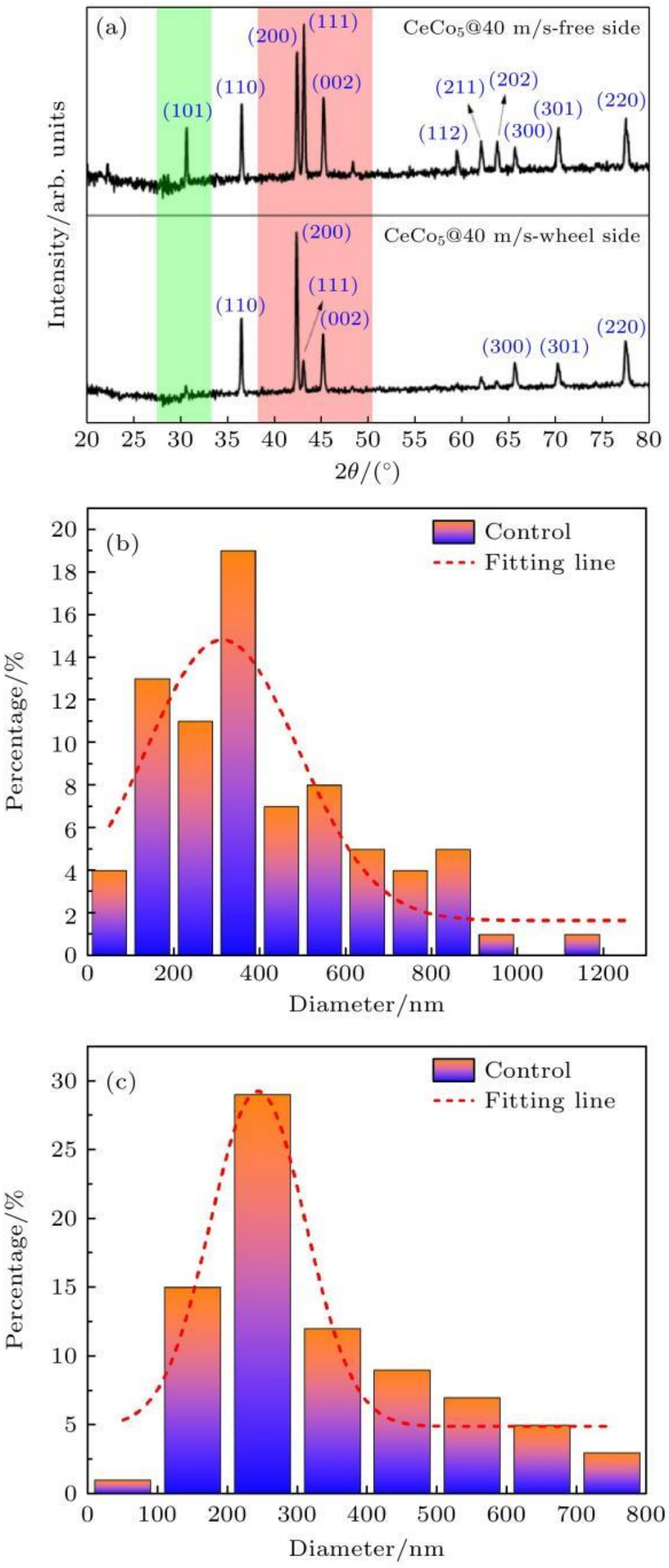

**Fig. 1 (a) XRD patterns of the free side and wheel side for $CeCo_5$ ribbons under 40 m/s; (b), (c) grain size distribution diagrams for $CeCo_5$ at 40 and 50 m/s (derived from statistical analysis of TEM images).**

The grain size, estimated by the Scherrer equation and verified via transmission electron microscopy (TEM), decreases as the roller linear velocity increases. TEM-based statistical analysis of the particle size distribution reveals an average grain size of approximately 400 nm at 40 m/s, which is larger than the 300 nm observed at velocities exceeding 50 m/s. This phenomenon is attributed to the significantly enhanced cooling rate resulting from increased roller linear velocity. As the linear velocity rises, the contact time between the alloy melt and the roller shortens, thereby improving heat transfer efficiency. The system achieves a greater degree of undercooling, which substantially increases the nucleation rate while drastically compressing the time available for grain growth. Consequently, the crystallization process accelerates, ultimately yielding a finer grain structure.

Figure 2 presents the hysteresis loops measured with the magnetic field oriented parallel and perpendicular to the ribbon plane. Ribbon samples prepared at roller speeds of 40 and 50 m/s both exhibit pronounced magnetic anisotropy. Specifically, the sample prepared at 40 m/s achieves an in-plane remanence ratio of 0.60 with a smooth demagnetization curve, whereas the out-of-plane remanence ratio is only 0.38. For the sample prepared at 50 m/s, the corresponding in-plane and out-of-plane remanence ratios are 0.58 and 0.33, respectively. The significant enhancement in in-plane remanence primarily stems from the alignment of the $c$-axis easy magnetization direction parallel to the in-plane magnetic field within the strongly textured roller-contact layer, even though this textured layer constitutes only a portion of the ribbon thickness. The coercivity is slightly higher in the out-of-plane direction, a phenomenon consistent with the domain wall pinning mechanism at grain boundaries. This mechanism has been widely confirmed in nanocrystalline $RECo_5$ systems, where fine grains effectively hinder domain wall motion[7,9].

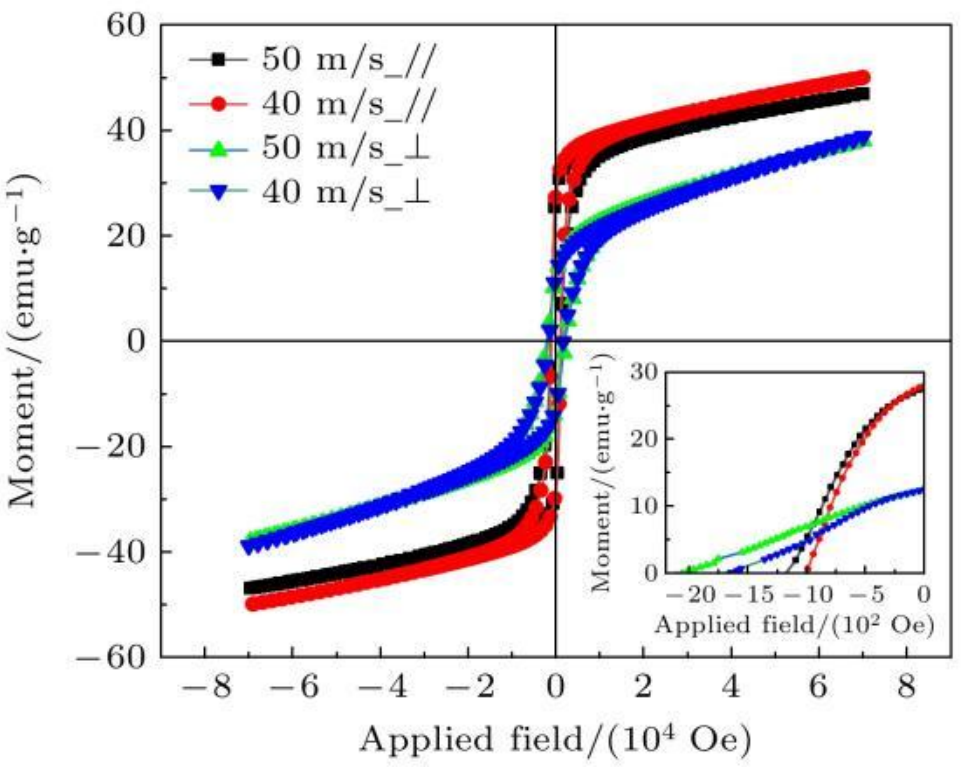

**Fig. 2 Hysteresis loops for the $CeCo_5$ ribbons of 40 and 50 m/s with applied field parallel (//) and vertical (⊥) to the ribbon plane.**

As shown in Fig. 3(a), neutron powder diffraction Rietveld refinement confirms that the sample adopts a hexagonal $CaCu_5$-type structure at 293 K, with the space group $P6/mmm$. The refined lattice parameters are $a = 4.952(1)$ Å and $c = 3.979(1)$ Å, which agree well with those reported for $CeCo_5$ by Daalderop et al.[19]. Figure 3(b) illustrates the ferromagnetic structure of $CeCo_5$, characterized by the propagation vector $\boldsymbol{k} = (0, 0, 0)$. The refinement results indicate that Co atoms occupying the two high-symmetry crystallographic sites, $2c$ and $3g$, possess magnetic moments of $0.767(22)\mu_B$ and $1.255(19)\mu_B$, respectively. Their combined contribution to the total magnetic moment per formula unit ranges from $6.5\mu_B$ to $7.1\mu_B$. In this class of intermetallic compounds, Ce ions typically exist in a mixed valence state comprising both trivalent and tetravalent configurations, resulting in a small or even nearly zero average effective magnetic moment[16]. Nevertheless, recent density functional theory calculations combined with dynamical mean-field theory for related Ce-based compounds demonstrate that the presence of Ce plays an indispensable role in inducing strong magnetocrystalline anisotropy in the system.

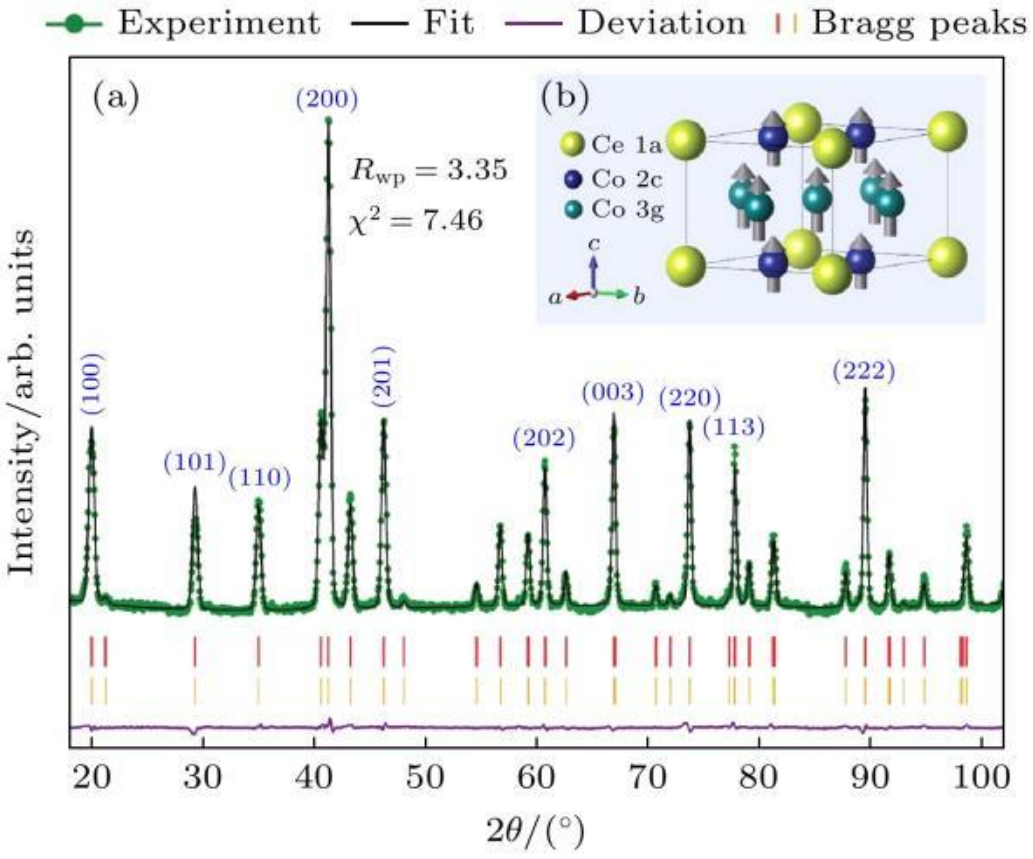

**Fig. 3 (a) Refined neutron diffraction pattern of 40 m/s $CeCo_5$ sample at 293 K; (b) scheme of $P6/mmm$ crystal structure and its magnetic structure with propagation vector $k$ = (0, 0, 0).**

Lorentz transmission electron microscopy (TEM) characterization visually reveals the evolution of magnetic domain structures with grain size. The samples for this Lorentz TEM analysis were prepared using ion milling. This method thins the ribbon from both sides, ensuring that the characterized region is closer to the center of the ribbon. For the ribbon prepared at a wheel speed of 40 m/s (Figure 4), the overall contrast is weak in both underfocus and overfocus modes. Only a few sparse magnetic domain walls are visible in the in-focus image. Local magnification and selected area electron diffraction results confirm that the sample has relatively coarse grains (approximately several hundred nanometers). The magnetic domain contrast is faint, exhibiting typical single-domain or quasi-single-domain behavior characteristic of large grains in the $RECo_5$ system[14]. In contrast, the 50 m/s ribbon (Figure 5) displays clear wavy and labyrinthine magnetic domains in defocus mode. The in-focus image clearly resolves transgranular domain walls that span multiple grains (indicated by yellow dashed circles). This indicates stronger exchange coupling and domain wall pinning effects within the finer microstructure. As the grain size decreases, the magnetic domains transition from a state with no distinct domain structure to a multi-domain state. This trend is highly consistent with observations in melt-spun $YCo_5$ and $PrCo_5$ ribbons, where grain refinement increases the density of pinning centers and thereby enhances coercivity[14,16].

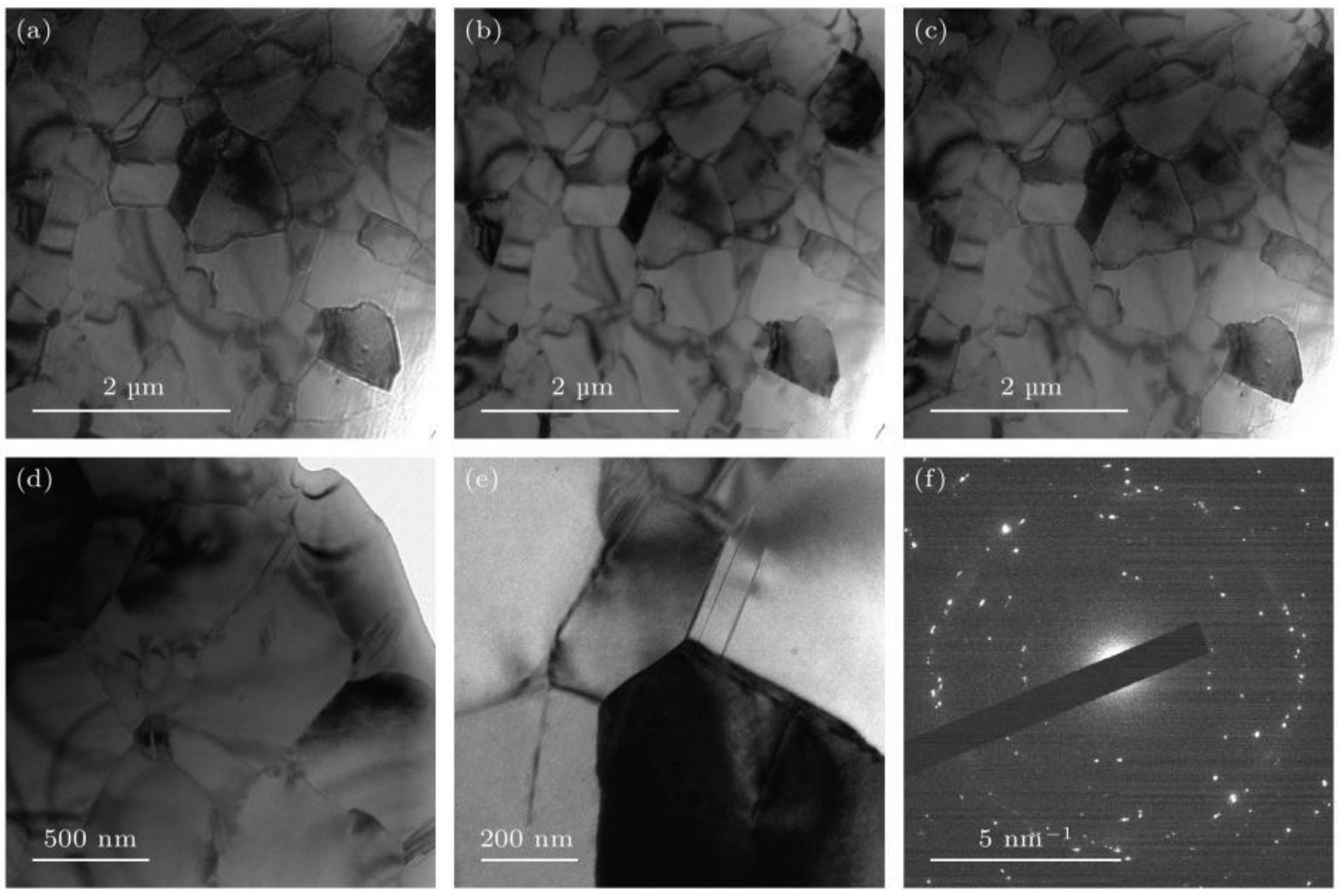

**Fig. 4 Lorentz transmission electron microscope (LTEM) images of 40 m/s in $CeCo_5$ ribbons: (a) Under-focus; (b) in-focus; (c) over-focus; (d), (e) enlarged in-focus LTEM image; (f) SAED pattern.**

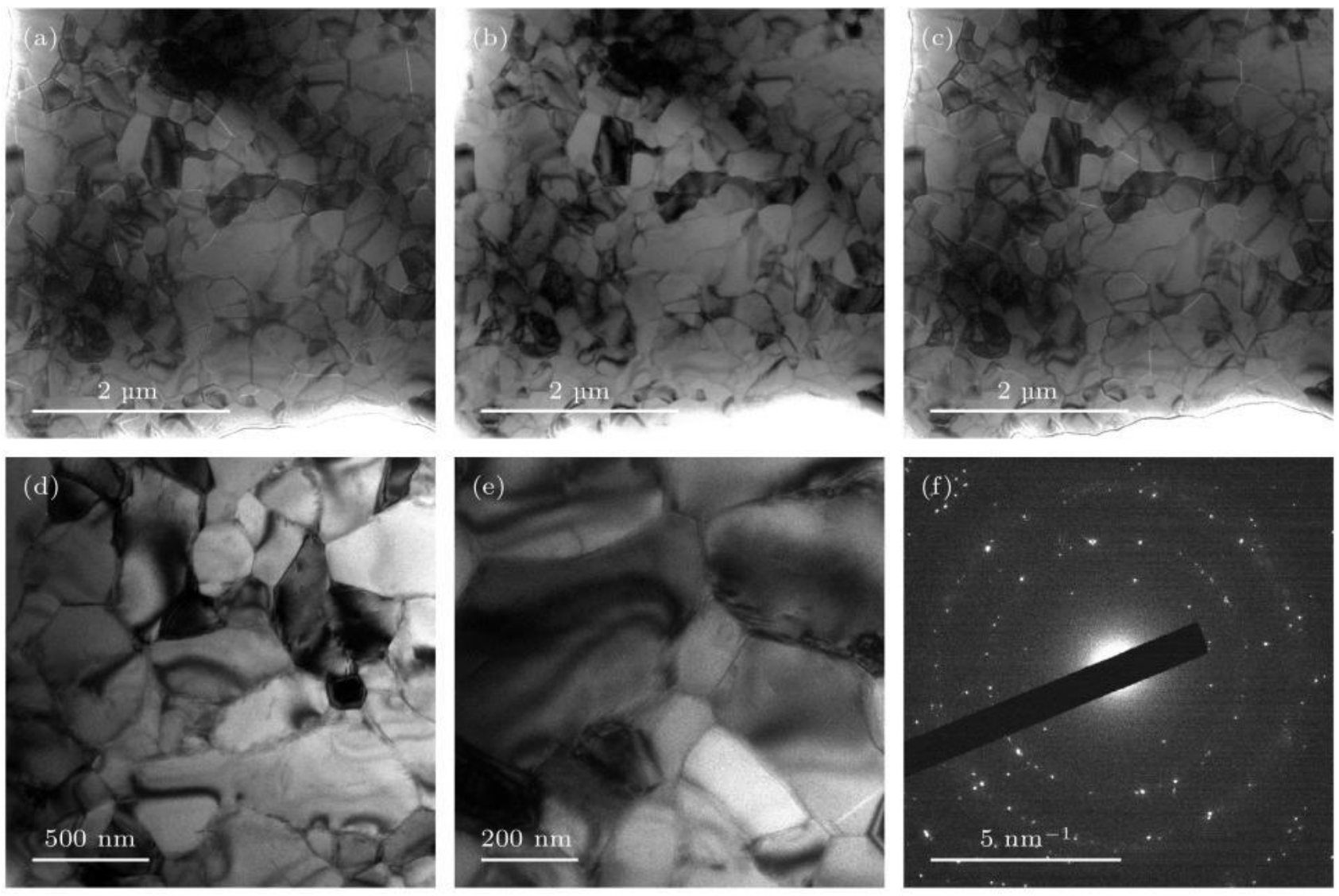

**Fig. 5 LTEM images of 50 m/s in $CeCo_5$ ribbons: (a) Under-focus; (b) in-focus; (c) over-focus; (d), (e) enlarged in-focus LTEM image; (f) SAED pattern.**

The functionally graded characteristics observed in the experiment, specifically the strong texture on the roll side and isotropic grains on the free surface side, originate from asymmetric cooling effects during solidification. Rapid heat extraction at the wheel interface promotes directional solidification and preferential crystal plane growth in the alloy. Conversely, the slower cooling rate on the free surface side leads to random grain nucleation. This self-organized intrinsic functional gradient distinguishes the $CeCo_5$ ribbons prepared in this work from traditional isotropic or uniformly textured magnets. It offers unique inherent advantages for bonded and composite magnets that require performance gradients along the thickness direction.

Single-phase $CeCo_5$ nanomagnets with significant *c*-axis in-plane texture on the roll side were successfully prepared using a simple high-speed melt spinning process. The grains on the free surface of the ribbon exhibit a random orientation distribution. This creates intrinsic structural and magnetic property gradients along the thickness direction of the sample. This asymmetric structural feature imparts pronounced macroscopic magnetic anisotropy to the material. At a wheel speed of 40 m/s, the in-plane remanence ratio reaches 0.60. Neutron diffraction results confirm that the sample possesses a $CaCu_5$-type crystal structure. Lorentz transmission electron microscopy observations indicate that as the grain size decreases, the magnetic domains gradually transition from a near-single-domain state to a multi-domain structure with clear features. The aforementioned functional gradient stems from the temperature field distribution during the rapid quenching process. This demonstrates that melt-spun $CeCo_5$ is a low-cost functional gradient permanent magnet material with significant application potential, capable of substantially reducing reliance on critical rare earth elements.

# 4 Discussion

As a typical 1:5 rare earth-cobalt compound with a hexagonal $CaCu_5$-type structure, the magnetic properties of $CeCo_5$ are highly coupled with its crystal structure. The inherent mixed valence state (trivalent/tetravalent) of Ce weakens the localization of 4f electrons, causing the intrinsic atomic magnetic moment to approach zero. The total magnetic moment and magnetocrystalline anisotropy of the system are primarily contributed by the Co sublattices at the inequivalent 2*c* and 3*g* crystallographic sites. This electronic structure and magnetic moment distribution have been clearly elucidated by early neutron diffraction and band structure studies[20]. Related high-pressure physics studies indicate significant magnetoelastic coupling effects in isostructural $RECo_5$ systems. Lattice distortion can induce the co-evolution of magnetic moments and anisotropy, providing a theoretical basis for optimizing the magnetic properties of $CeCo_5$ through strain regulation[21]. Recent studies on melt spinning and microstructural modification further confirm that rapid quenching can form a native gradient structure within $CeCo_5$ ribbons, characterized by fine-grained texture on the roll side and coarse-grained disorder on the free surface. The differentiation in grain size directly drives the transition of magnetic domains from single-domain to multi-domain configurations, effectively enhancing domain wall pinning and macroscopic magnetic anisotropy[22-24]. This study focuses on the research objective of achieving synergistic regulation of the structure and magnetic properties of $CeCo_5$ nanomagnets and developing functional gradient permanent magnet materials with low rare earth dependence. We employed high-speed melt spinning for preparation and characterization. By combining various characterization techniques, including XRD, neutron diffraction, PPMS, and LTEM, we systematically analyzed the intrinsic correlations among process parameters, microstructure, and magnetic properties. The following important conclusions were drawn, each supported by clear experimental evidence:

1) High-speed melt spinning can efficiently prepare single-phase $CeCo_5$ nanomagnets and achieve gradient regulation of crystal texture. Experimental evidence shows that a single-phase hexagonal structure of the $CaCu_5$ type (space group $P6/mmm$) can be obtained at wheel speeds of 40—50 m/s. The lattice parameters refined from neutron diffraction, $a$ = 4.952(1) Å and $c$ = 3.979(1) Å, align closely with those reported by Daalderop et al.[19]. Due to the temperature gradient as high as $10^6$ K/s at the wheel interface, the roll side of the ribbon undergoes directional solidification and forms a significant $c$-axis in-plane preferred orientation. In contrast, the slower cooling rate on the free surface results in randomly oriented grains. This ultimately forms an intrinsic microstructural gradient along the thickness direction, a feature that distinguishes it from the uniform texture or isotropic structure of traditional melt-spun $RECo_5$ magnets.

2) The microstructural gradient imparts distinct macroscopic magnetic anisotropy to $CeCo_5$ nanomagnets, and grain size regulation enables controllable evolution of the magnetic domain structure. Experimental results show that the in-plane remanence ratio of samples prepared at a wheel speed of 40 m/s reaches 0.60, which is significantly higher than the out-of-plane value of 0.38. This enhancement effect arises from the parallel alignment of the $c$-axis easy magnetization direction with the in-plane magnetic field in the textured layer on the roll side, even though this textured layer constitutes only part of the ribbon thickness. LTEM observations confirm that as the wheel speed increases (and grain size decreases), the magnetic domain structure gradually transitions from a near-single-domain (quasi-single-domain) state at 40 m/s to a wavy, labyrinthine multi-domain structure at 50 m/s. Transgranular domain walls spanning multiple grains also appear. This indicates that grain refinement enhances exchange coupling and domain wall pinning effects. This is consistent with the magnetic domain evolution laws observed in $YCo_5$ and $PrCo_5$ melt-spun ribbons[14,19]. However, this study achieves synergistic regulation of magnetic domain structure and functional gradient in the $CeCo_5$ system for the first time.

3) Melt-spun $CeCo_5$ nanomagnets possess significant advantages of low cost and low rare earth dependence, providing a new pathway for the engineering application of light rare earth permanent magnet materials. Compared with traditional rare earth permanent magnet materials such as $SmCo_5$ and $PrCo_5$, Ce is abundant and inexpensive. Although the mixed valence state of Ce leads to a weak magnetic moment for Ce ions, the $CeCo_5$ magnets prepared in this study maintain good magnetic properties due to the magnetic moment contribution from Co atoms (the Co magnetic moments at the $2c$ and $3g$ sites are $0.767(22)\mu_B$ and $1.255(19)\mu_B$, respectively). Furthermore, the self-organized functional gradient structure requires no additional complex processes. This solves the problems of low coercivity and poor structural uniformity in traditional $CeCo_5$ magnets, addressing the difficulty in existing research of simultaneously achieving single-phase structure, texture regulation, and gradient characteristics.

# 5 Conclusion

In summary, this study successfully prepared single-phase $CeCo_5$ nanomagnets with structural and magnetic property gradients using a simple high-speed melt spinning process. We clarified the regulation mechanism of the temperature field distribution on the texture gradient and revealed the correlation laws between microstructure, magnetic properties, and magnetic domain structure. The application potential of $CeCo_5$ as a low rare earth-dependent functional gradient permanent magnet material was confirmed. The research objective of optimizing the preparation process of $CeCo_5$ and regulating its microstructure and magnetic properties was achieved. This provides experimental evidence and technical reference for the high-performance and low-cost development of light rare earth permanent magnet materials.

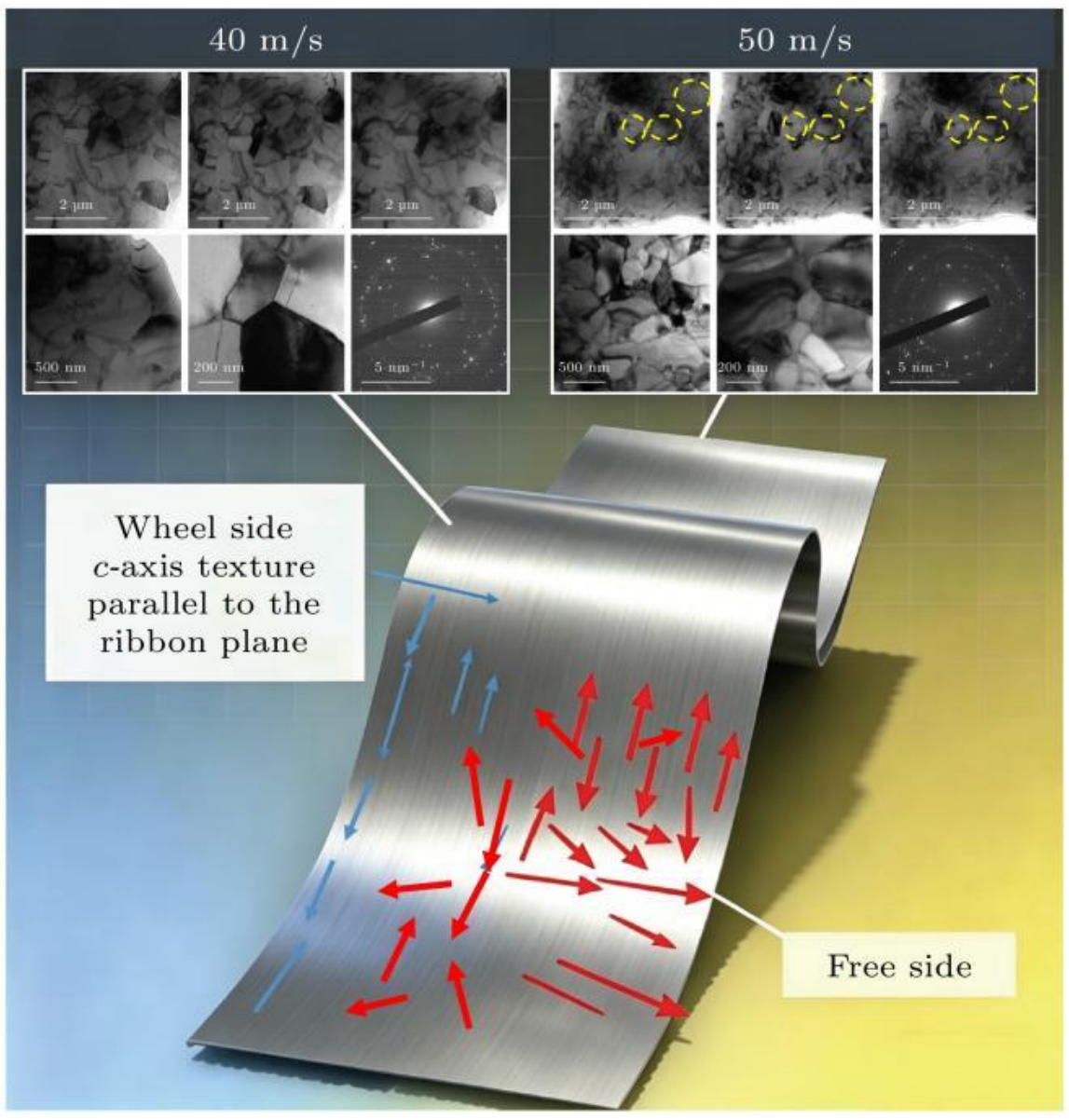

# References

[1] Polin N, Shen S, Maccari F, Aubert A, Adabifiroozjaei E, Smoliarova T, Yang Y, Chen X, Skourski Y, Saxena A, Kovács A, Dunin-Borkowski R E, Farle M, Xu B X, Molina-Luna L, Gutfleisch O, Gault B, Skokov K 2026 *Acta Mater.* **307**

121906

[2] Wang H, Zhang D, Li Y, Yang J, Song W, Liu W, Yue M 2023 *J. Alloys Compd.* **934** 168071

[3] Yang Z, Wang Y, Xu H, Wu Q, Zhang H, Liu W, Yue M 2024 *ACS Appl. Nano Mater.* **7** 4252

[4] Zhang H, Aubert A, Maccari F, Dietz C, Yue M, Gutfleisch O, Skokov K 2024 *J. Alloys Compd.* **993** 174570

[5] Sharma S, Hildebrandt E, Major M, Komissinskiy P, Radulov I, Alff L 2018 *J. Magn. Magn. Mater.* **452** 80

[6] Fartushna I, Mardani M, Khvan A, Cheverikin V, Ivanov D, Kondratiev A, Dinsdale A 2018 *J. Alloys Compd.* **765** 644

[7] Lamichhane T N, Onyszczak M T, Palasyuk O, Sharikadze S, Kim T H, Lin Q S, Kramer M J, McCallum R W, Wysocki A L, Nguyen M C, Antropov V P, Pandey T, Parker D, Bud’ko S L, Canfield P C, Palasyuk A 2019 *Phys. Rev. Appl.* **11** 014052

[8] Klein H P, Menth A, Perkins R S 1975 *Physica B+C* **80** 153

[9] Zhang J J, Gao H M, Yan Y, Bai X, Su F, Wang W Q, Du X B 2012 *J. Magn. Magn. Mater.* **324** 3272

[10] Lu L, Yan Y, Du X B, Wang W Q, Zhang B, Su F, Zhang Z S, Li S F, Wang F, Jin H M, Xia H 2009 *J. Magn. Magn. Mater.* **321** 2382

[11] Zhang C, Qian H D, Yang W Y, Han J Z, Chen X G, Yang J B 2025 *Chin. Phys. B* **34** 077501

[12] Zhang X F, Liu L B, Li Y Q, Zhang D T, Liu W Q, Yue M 2024 *Chin. Phys. B* **33** 097503

[13] Shi Z H, Hu X Z, Zhou H B, Tian Z Y, Hu F X, Chen Y Z, Sun Z G, Shen B G 2025 *Acta Phys. Sin.* **74** 027501

[14] Santana Gil A, Sanchez Ll J L, Valenzuela R, Hernando B, Pérez M J, Santos J D 2007 *J. Magn. Magn. Mater.* **316** e312

[15] Hilleke K P, Fredrickson R T, Vinokur A I, Fredrickson D C 2017 *Cryst. Growth Des.* **17** 1610

[16] Moze O, Pareti L, Paoluzi A, Buschow K H J 1996 *Phys. Rev. B* **53** 11550

[17] Onyszczak M T, Lamichhane T N, Bud’ko S L, Canfield P C, Palasyuk A 2019 *J. Magn. Magn. Mater.* **482** 192

[18] Yan A R, Zhang W Y, Zhang H W, Shen B G 2000 *J. Magn. Magn. Mater.* **210** 10

[19] Daalderop G H O, Kelly P J, Schuurmans M F H 1996 *Phys. Rev. B* **53** 14415

[20] Nordström L, Eriksson O, Brooks M S S, Johansson B 1990 *Phys. Rev. B* **41** 9111

[21] Rosner H, Koudela D, Schwarz U, Handstein A, Hanfland M, Opahle I, Koepernik K, Kuz’min M, Müller K H, Mydosh J, Richter M 2006 *Nat. Phys.* **2** 469

[22] Asali A, Fidler J, Suess D 2019 *J. Magn. Magn. Mater.* **485** 61

[23] Chang H W, Guo Y M, Liao S H, Chang W C, Shaw C C 2020 *J. Alloys Compd.* **821** 153271

[24] Chang H W, Ou W C, Lee Y I, Shih C W, Chang W C, Yang C C, Shaw C C 2018 *J. Alloys Compd.* **747** 236